\documentclass[11pt]{article}
\usepackage[letterpaper,margin=1in]{geometry}
\usepackage{amsmath,amssymb,amsthm,cite,url}
\newtheorem{theorem}{Theorem}
\newtheorem{lemma}{Lemma}

\newtheorem{corollary}{Corollary}
\theoremstyle{remark}
\newtheorem{remark}{Remark}

\newcommand{\R}{\mathbf{R}}
\newcommand{\T}{\mathbf{T}}
\newcommand{\W}{\mathbf{W}}
\newcommand{\B}{\mathbf{B}}
\newcommand{\I}{\mathbf{I}}
\newcommand{\J}{\mathbf{J}}
\newcommand{\PP}{\mathbf{P}}
\newcommand{\M}{\mathbf{M}}
\newcommand{\Hb}{\mathbf{H}}
\newcommand{\Fb}{\boldsymbol{\Phi}}
\newcommand{\Sg}{\boldsymbol{\Sigma}}
\newcommand{\Dl}{\boldsymbol{\Delta}}
\newcommand{\Gm}{\boldsymbol{\Gamma}}
\newcommand{\Pf}{\mathbf{Z}}
\newcommand{\e}{\mathbf{e}}

\newcommand{\wb}{\mathbf{w}}
\newcommand{\qb}{\mathbf{q}}
\newcommand{\xb}{\mathbf{x}}

\title{The Butterfly Is Universal:\\ Symmetric Folds of AR($p$) Karhunen--Lo\`eve Transforms}

\author{Yuriy A. Reznik\\
Massachusetts Institute of Technology, Cambridge, MA, USA\\
\texttt{yreznik@mit.edu}}
\date{}

\begin{document}
\maketitle

\begin{abstract}
The Karhunen--Lo\`eve transform (KLT) of every stationary source factors through a sum\slash difference butterfly: one orthonormal fold splits the exact KLT into two half-size transforms and a merging permutation, halving the cost of applying it. We assemble this universal fold from classical results on centrosymmetric and Toeplitz eigenproblems, and ask when it \emph{recurses}---when the two half-size transforms are again the same transform at half length. We show that this self-similarity holds for stationary autoregressive sources of every order $p$: at even lengths $N=2M$ with $M\ge p$, each half-size transform is the KLT of the same source at half length, followed by an orthogonal correction stage generated by a rank-$p$ perturbation. The perturbation is fully explicit. In the inverse-covariance domain it occupies only a $p{\times}p$ block next to the fold, and its entries are closed-form polynomials in the AR coefficients. The correction stages have Cauchy structure, so standard fast-summation methods apply them in near-linear time, and the full recursion yields practical $O(pN\log N)$ algorithms for the AR($p$) KLT. An example implementation of the derived factorizations, with validation tests against full-matrix references, is provided as an open-source toolbox.
\end{abstract}


\section{Introduction}
\label{sec:intro}

The \emph{Karhunen--Lo\`eve transform} (KLT) of a stationary source is the orthogonal transform that represents the signal in the eigenbasis of its covariance matrix. It decorrelates the signal exactly and packs its energy optimally, which makes it the classical reference point of transform coding \cite{JayantNoll84}. In practice its role is usually played by the \emph{discrete cosine transform} (DCT) \cite{ANR74}, and the reason is a limit: for a first-order autoregressive (AR(1)) source, whose exact KLT was derived by Ray and Driver \cite{RayDriver70}, the KLT converges to the DCT-II as the correlation coefficient approaches one---a limit established by Clarke in 1981 \cite{Clarke81}.

Away from this limit, the exact KLT has long been treated as an unstructured eigenproblem: a dense matrix, computed numerically, applied at cost $O(N^2)$. This paper shows that the exact KLT has explicit structure, at two levels of generality.

The first level needs nothing but stationarity: for \emph{every} stationary source and every even length $N=2M$, the exact KLT factors as
\begin{equation}
\W_N=\PP_N\bigl[\mathbf{V}^{(s)}_{M}\oplus\mathbf{V}^{(a)}_{M}\bigr]\B_N,
\label{eq:universal}
\end{equation}
where $\B_N$ is the sum\slash difference butterfly, which pairs each sample with its mirror image, $\PP_N$ is a permutation, and $\mathbf{V}^{(s)}_{M},\mathbf{V}^{(a)}_{M}$ are the KLTs of the two $M{\times}M$ matrices $\R_M\pm\Hb_M$, the covariance matrices of the sums and of the differences. Here $\R_N$ and $\R_M$, with entries $[\R_N]_{ij}=r_{|i-j|}$, are the source covariance matrices at full and half length, built from the autocovariance sequence of the original process, $r_l$ being the covariance between samples $l$ steps apart, and $\Hb_M$, with entries $[\Hb_M]_{ij}=r_{N-1-i-j}$, is the $M{\times}M$ Hankel matrix collecting the same autocovariances read across the fold, i.e., between the two halves of the block. As is evident, a single fold already halves the cost of applying the exact KLT of any stationary source. Stated this way, however, the factorization \eqref{eq:universal} raises a question: the fold always splits the transform in two, but when does it \emph{recurse}, so that each half can be folded the same way again? Recursion requires the two half-size problems to be the \emph{same} problem at half length, up to corrections of constant rank, and for a generic stationary source they are not.

The second level is the answer, and it is the main contribution of this paper: \emph{self-similarity} holds for stationary autoregressive sources of \emph{every} order $p$. At every even length $N=2M$ with $M\ge p$,
\begin{equation}
\W_N=\PP_N\Bigl[\bigl(\mathbf{Q}_M^{(s)}\W_{M}\bigr)\oplus\bigl(\mathbf{Q}_M^{(a)}\W_{M}\bigr)\Bigr]\B_N,
\label{eq:main}
\end{equation}
where $\B_N$ is the sum\slash difference butterfly, $\W_M$ is the \emph{same} transform at half length, $\mathbf{Q}_M^{(s)},\mathbf{Q}_M^{(a)}$ are orthogonal \emph{correction stages}, and $\PP_N$ is a permutation. All factors in \eqref{eq:main}, including the correction stages $\mathbf{Q}_M^{(s)},\mathbf{Q}_M^{(a)}$, are fixed constants of the source. They can be computed offline, once per source model. Applied recursively, the factorization yields practical $O(pN\log N)$ algorithms for the transform.

Related prior work spans four directions. \emph{Numerical eigenproblems}: the classical reducibility results for centrosymmetric and symmetric Toeplitz matrices \cite{Andrew73,CantoniButler,Makhoul81,Morgera82} halve the eigenproblem, and Trench's eigensolvers \cite{Trench88} compute eigenpairs of rationally generated symmetric Toeplitz matrices---precisely the covariances of AR sources---efficiently. These methods deliver numerical eigenpairs, not a factored form of the transform itself. \emph{Fixed transforms}: the DCT itself is the earliest and best-known KLT approximation \cite{ANR74}, and the sinusoidal family of Jain \cite{Jain79} extends it. Graph-based transforms learn a sparse graph directly from data---no source model is presupposed---and use its Fourier basis in place of the KLT \cite{Egilmez20}, with symmetry-based variants drawing butterfly-type savings from graph symmetries \cite{Gnutti25}. \emph{Data-dependent updates of fixed transforms}: the recent DCT+ family reaches $O(N\log N)$ complexity for graph Fourier transforms of rank-one updates of the path graph, factored as the DCT followed by a Cauchy matrix \cite{Fernandez25,IntDTT25}. \emph{Exact factorizations of the KLT itself}: closest of all, the case $p=1$ of \eqref{eq:main} was recently established in \cite{AR1}, and \cite{SPIE26}, reached independently of \cite{Fernandez25}, uses the same rank-one update to map the exact AR(1) KLT onto the flow graph of the fast DCT \cite{CSF77}. The present paper extends this fourth direction to every order $p$, with rank-$p$ corrections recurring at every scale.

Sections~\ref{sec:prelim} and \ref{sec:universal} set up and prove the universal fold, Sections~\ref{sec:fold} and \ref{sec:factor} derive the AR($p$) recursion and its complexity, and Section~\ref{sec:impl} describes the open-source toolbox \cite{arpklt}.

\section{Preliminaries}
\label{sec:prelim}

\textbf{Notation.}
Matrices are boldface capitals and vectors are boldface lowercase. A subscript ($N$, $M$, $p$, \dots) marks the block length a matrix belongs to, which is its size when the matrix is square. Other sizes are stated where the matrix is defined. Entries are written $[\mathbf{X}]_{ij}$ for a matrix $\mathbf{X}$ and $x_i$ for a vector $\xb$. $\I_N$, $\J_N$, and $\mathbf{0}_N$ are the $N{\times}N$ identity, counteridentity (reversal), and zero matrices, and $\mathbf{0}_{m\times n}$ is the $m{\times}n$ zero block. $\oplus$ is the direct sum. Entries of vectors and matrices are indexed from $0$, and $\e_k$ is the unit vector whose entry $k$ is $1$ and whose other entries are $0$. Throughout, $N=2M$ is even. A length-$N$ vector $\wb$ is symmetric if $\J_N\wb=\wb$ and antisymmetric if $\J_N\wb=-\wb$.

\textbf{Source.}
Let $\{x_k\}_{k\in\mathbb{Z}}$ be a stationary, zero-mean, unit-variance AR($p$) source,
\begin{equation}
x_k=\sum_{i=1}^{p}a_ix_{k-i}+e_k,
\label{eq:model}
\end{equation}
where $a_1,\dots,a_p$ are the \emph{AR coefficients}, the innovations $e_k$ are white, with variance $\sigma^2=E[e_k^2]$, and $a_p\neq0$. Its characteristic polynomial
\begin{equation}
a(z)=1-a_1z-\dots-a_pz^p=\prod_{t=1}^{p}(1-z_tz)
\label{eq:charpoly}
\end{equation}
factors over the \emph{poles} $z_t$, all inside the unit circle: $|z_t|<1$ (a stable model). The autocovariance of the source at integer \emph{lag} $l$ is
\begin{equation}
r_l=E[x_kx_{k+l}].
\label{eq:acf}
\end{equation}
By stationarity, it does not depend on $k$. It is even in the lag: $r_{-l}=r_l$. It also obeys the Yule--Walker recursion \cite{Makhoul75}
\begin{equation}
r_l=\sum_{i=1}^{p}a_ir_{l-i},\qquad l\ge1.
\label{eq:yw}
\end{equation}

\textbf{Covariance and KLT.}
The covariance matrix of a block $\xb=(x_0,\dots,x_{N-1})^{\mathsf T}$ of $N$ consecutive samples is
\begin{equation}
\R_N=E[\xb\xb^{\mathsf T}],\qquad [\R_N]_{ij}=r_{|i-j|}.
\label{eq:cov}
\end{equation}
It is symmetric, positive definite, and Toeplitz, hence \emph{centrosymmetric}: unchanged when its rows and columns are both reversed, $\J_N\R_N\J_N=\R_N$ (a property independent of symmetry). The KLT of the block is the \emph{analysis} transform $\W_N$: the orthogonal matrix whose rows are the unit eigenvectors of $\R_N$, in decreasing eigenvalue order, so that
\begin{equation}
\W_N\R_N\W_N^{\mathsf T}=\operatorname{diag}(\lambda_1,\dots,\lambda_N),\qquad \lambda_1\ge\dots\ge\lambda_N,
\label{eq:klt}
\end{equation}
that is, the coefficients $\W_N\xb$ are uncorrelated with decreasing variances. Rows are defined up to sign, and the spectrum of $\R_N$ is assumed \emph{simple}, all eigenvalues distinct, at every block length $N$ in use. For $p=1$ this always holds \cite{RayDriver70}. For $p\ge2$ it can fail only on a measure-zero set of coefficients.\footnote{A repeated eigenvalue occurs only when the discriminant of $\R_N$ is zero. On the open, connected set of all stable coefficient vectors $(a_1,\dots,a_p)$, with $a_p=0$ allowed, the autocovariances are rational functions of the coefficients, so this discriminant is real-analytic. At a point with $a_1\neq0$ and $a_2{=}\dots{=}a_p{=}0$ the source is AR(1) and all eigenvalues are distinct \cite{RayDriver70}, so the discriminant is nonzero there and in a neighborhood. A real-analytic function on a connected set that is not identically zero vanishes only on a measure-zero set, so repeated eigenvalues occur only on such an exceptional set of parameters, for each $N$ and hence, as a countable union, for all $N$ at once.}

\textbf{Butterfly.}
The scaled sums and differences of mirror-image samples, $u_k=(x_k+x_{N-1-k})/\sqrt2$ and $v_k=(x_k-x_{N-1-k})/\sqrt2$ for $k=0,\dots,M{-}1$, are produced by the orthonormal \emph{butterfly}
\begin{equation}
\B_N=\frac{1}{\sqrt2}\begin{pmatrix}\I_M&\J_M\\ \I_M&-\J_M\end{pmatrix}.
\label{eq:butterfly}
\end{equation}
For any symmetric centrosymmetric $\mathbf{X}_N$, the two-sided product $\B_N\mathbf{X}_N\B_N^{\mathsf T}$ is block-diagonal, with blocks $[\mathbf{X}_N]_{ij}\pm[\mathbf{X}_N]_{i,N-1-j}$, $0\le i,j\le M{-}1$, acting on the sums and on the differences, respectively \cite{CantoniButler}. We call the corresponding halves of every factorization below the \emph{sum branch} and the \emph{difference branch}.

\section{The universal fold}
\label{sec:universal}

Theorem~\ref{thm:universal} combines two facts from Section~\ref{sec:prelim}: the covariance matrix of a stationary source is Toeplitz, hence centrosymmetric, and the butterfly block-diagonalizes every symmetric centrosymmetric matrix. In signal terms, the butterfly replaces the block by the sums $u_k$ and differences $v_k$ of \eqref{eq:butterfly}, block-diagonality says that the sums are uncorrelated with the differences, and the two diagonal blocks are their covariance matrices. The KLT of the block is therefore the butterfly, then the KLTs of the sums and of the differences, then a merge.

\begin{theorem}[Universal fold of stationary KLTs]
\label{thm:universal}
Let $N=2M$ be even, and let $\{x_k\}$ be a wide-sense stationary source with autocovariance $\{r_l\}$, such that its covariance matrix $\R_N$, $[\R_N]_{ij}=r_{|i-j|}$, has simple spectrum. Then
\begin{equation}
\B_N\R_N\B_N^{\mathsf T}=(\R_M+\Hb_M)\oplus(\R_M-\Hb_M),
\label{eq:covfold}
\end{equation}
with the $M{\times}M$ Hankel \emph{wrap matrix} $\Hb_M$, $[\Hb_M]_{ij}=r_{N-1-i-j}$, and consequently the factorization \eqref{eq:universal} holds,
\[
\W_N=\PP_N\bigl[\mathbf{V}^{(s)}_{M}\oplus\mathbf{V}^{(a)}_{M}\bigr]\B_N,
\]
where $\mathbf{V}^{(s)}_{M},\mathbf{V}^{(a)}_{M}$ are the KLTs of $\R_M+\Hb_M$ and $\R_M-\Hb_M$, and $\PP_N$ is the permutation that merges the two branch eigenvalue lists into one decreasing list. Through $\B_N$, the sum branch supplies the $M$ symmetric rows of $\W_N$ and the difference branch the $M$ antisymmetric ones. The superscripts $(s)$ and $(a)$ refer to these two families.
\end{theorem}

\begin{proof}
$\R_N$ is symmetric Toeplitz, hence centrosymmetric, so $\B_N\R_N\B_N^{\mathsf T}$ is block-diagonal with blocks $[\R_N]_{ij}\pm[\R_N]_{i,N-1-j}$ \cite{CantoniButler}. Substituting $[\R_N]_{i,N-1-j}=r_{N-1-i-j}$ gives \eqref{eq:covfold}.

Write $\mathbf{F}_N=\bigl[\mathbf{V}^{(s)}_{M}\oplus\mathbf{V}^{(a)}_{M}\bigr]\B_N$ for the product of all factors of \eqref{eq:universal} except $\PP_N$, and let $\lambda^{(s)}_1\ge\dots\ge\lambda^{(s)}_M$ and $\lambda^{(a)}_1\ge\dots\ge\lambda^{(a)}_M$ be the eigenvalues of $\R_M{+}\Hb_M$ and $\R_M{-}\Hb_M$, the orders in which the two KLTs list their rows. As a product of orthogonal matrices, $\mathbf{F}_N$ is orthogonal, and by \eqref{eq:covfold},
\[
\mathbf{F}_N\R_N\mathbf{F}_N^{\mathsf T}
=\operatorname{diag}\bigl(\lambda^{(s)}_1,\dots,\lambda^{(s)}_M,\lambda^{(a)}_1,\dots,\lambda^{(a)}_M\bigr).
\]
The $N$ rows of $\mathbf{F}_N$ are therefore orthonormal eigenvectors of $\R_N$: for $j=1,\dots,M$, the $j$-th row carries $\lambda^{(s)}_j$ and the $(M{+}j)$-th row carries $\lambda^{(a)}_j$. The $j$-th row equals $\tfrac{1}{\sqrt2}\,(\mathbf{v}^{\mathsf T},\,\mathbf{v}^{\mathsf T}\J_M)$, where $\mathbf{v}^{\mathsf T}$ is the $j$-th row of $\mathbf{V}^{(s)}_{M}$, and this vector is fixed by $\J_N$: it is symmetric. Likewise the $(M{+}j)$-th row equals $\tfrac{1}{\sqrt2}\,(\mathbf{v}^{\mathsf T},\,-\mathbf{v}^{\mathsf T}\J_M)$ for the $j$-th row $\mathbf{v}^{\mathsf T}$ of $\mathbf{V}^{(a)}_{M}$, and is antisymmetric.

Because \eqref{eq:covfold} is an orthogonal similarity, the concatenated list $\bigl(\lambda^{(s)}_1,\dots,\lambda^{(s)}_M,\lambda^{(a)}_1,\dots,\lambda^{(a)}_M\bigr)$ is precisely the spectrum of $\R_N$, and by hypothesis its $N$ values are distinct. For $k=1,\dots,N$ let $\pi(k)$ be the position in this list of its $k$-th largest value, and let $\PP_N$ be the permutation matrix whose $k$-th row has its single $1$ in the $\pi(k)$-th column. The $k$-th row of $\PP_N\mathbf{F}_N$ is then the $\pi(k)$-th row of $\mathbf{F}_N$, so the rows of $\PP_N\mathbf{F}_N$ are unit eigenvectors of $\R_N$ in decreasing-eigenvalue order. Since every eigenvalue is simple, its unit eigenvector is unique up to sign, so $\W_N=\PP_N\mathbf{F}_N$ up to row signs, which is \eqref{eq:universal}. The parity count follows: the sum branch contributes the $M$ symmetric rows and the difference branch the $M$ antisymmetric ones.
\end{proof}

\begin{remark}[Attribution]
\label{rem:attribution}
The substance of Theorem~\ref{thm:universal} is classical: the parity structure and half-size reducibility of centrosymmetric and symmetric Toeplitz eigenproblems, with their computational value, go back to Andrew \cite{Andrew73}, Cantoni and Butler \cite{CantoniButler}, Makhoul \cite{Makhoul81}, and Morgera \cite{Morgera82}. The theorem only assembles these facts into a statement about the transform: the butterfly is the universal first stage of every stationary KLT---the same stage with which fast DCT algorithms begin \cite{CSF77}.
\end{remark}

For a generic stationary source that is where the structure ends: by Kronecker's theorem \cite{Iohvidov82}, the rank of the wrap matrix $\Hb_M$ stays bounded as $M$ grows only when the autocovariance obeys a finite linear recurrence, that is, only for rational power spectra. For any other source the deviation $\pm\Hb_M$ of the branches from $\R_M$ has rank growing with $M$, and no fixed-rank correction relates them to the half-length KLT. All-pole sources, we now show, are self-similar under the fold at every order.

\section{Self-similar folds of AR($p$) sources}
\label{sec:fold}

For an AR($p$) source with $M\ge p$, the wrap matrix $\Hb_M$ has low rank. By \eqref{eq:yw}, every column of $\Hb_M$ with index $j\le M{-}1{-}p$ satisfies $[\Hb_M]_{ij}=\sum_{t=1}^{p}a_t[\Hb_M]_{i,j+t}$, a fixed combination of the $p$ columns following it, so $\operatorname{rank}\Hb_M\le p$. In the inverse domain the perturbation is not only of low rank but confined to a small block, as we now show.

\textbf{Generator.}
Computations are cleanest in the inverse domain, and the reason is the Markov property. An AR($p$) source forgets its past beyond $p$ samples, and the inverse covariance---the \emph{precision matrix}---has a zero in position $(i,j)$ whenever samples $i$ and $j$ are conditionally independent given the rest. For an AR($p$) source the precision matrix is therefore banded with \emph{bandwidth} $p$, meaning that its entries vanish beyond $p$ diagonals on either side of the main one, which is classical \cite{Siddiqui58,Galbraith74}. Define the \emph{generator}
\begin{equation}
\T_N\triangleq\sigma^2\R_N^{-1}.
\label{eq:generator}
\end{equation}
For $p=1$, writing $a_1=\rho$, this is $(1-\rho^2)\R_N^{-1}$. Eigenvectors of $\R_N$ are eigenvectors of $\T_N$, with eigenvalue $\lambda$ replaced by $\sigma^2/\lambda$, so the change of domain reverses the eigenvalue order and changes nothing else. The entries of $\T_N$ are built from two derived sets of constants. The first are the taps of the \emph{whitening filter}, which recovers the innovations from the samples \cite{Makhoul75}:
\begin{equation}
e_k=\sum_{m=0}^{p}\alpha_mx_{k-m},\qquad \alpha_0=1,\quad \alpha_m=-a_m,
\label{eq:whitening}
\end{equation}
with $\alpha_m=0$ for $m>p$. The second are the \emph{symbol coefficients}, the autocorrelation of the taps:
\begin{equation}
g_l=\sum_{m\ge0}\alpha_m\alpha_{m+l},\qquad l\ge0,
\label{eq:symbol}
\end{equation}
so that $g_l=0$ for $l>p$. Equivalently, $a(z)\,a(1/z)=\sum_{|l|\le p}g_lz^l$ with $g_{-l}=g_l$.
The fold rests on the following explicit form of the generator.

\begin{lemma}[Structure of the generator]
\label{lem:gen}
Let $N\ge p$ and let $\Fb_N$ be the $(N{-}p)\times N$ banded Toeplitz filter matrix with entries $[\Fb_N]_{m,i}=\alpha_{p+m-i}$. Then
\begin{equation}
\T_N=\Fb_N^{\mathsf T}\Fb_N+\bigl(\T_p\oplus\mathbf{0}_{N-p}\bigr),
\label{eq:genstruct}
\end{equation}
with $\T_p=\sigma^2\R_p^{-1}$ independent of $N$. Consequently $\T_N$ is banded of bandwidth $p$ and centrosymmetric, and for $N\ge2p$ it takes the Toeplitz values $[\T_N]_{ij}=g_{|i-j|}$ everywhere outside its two $p{\times}p$ corner blocks, $i,j<p$ and $i,j\ge N{-}p$.
\end{lemma}

\begin{proof}
Let $\mathbf{n}=(x_0,\dots,x_{p-1},e_p,\dots,e_{N-1})^{\mathsf T}=\mathbf{A}_N\xb$, where $\mathbf{A}_N$ stacks the block row $[\,\I_p\ \ \mathbf{0}_{p\times(N-p)}\,]$ over the whitening rows $\Fb_N$, which recover the innovations for $k\ge p$. Each innovation is uncorrelated with all earlier samples and with the other innovations, so $\operatorname{Cov}(\mathbf{n})=\R_p\oplus\sigma^2\I_{N-p}$. The matrix $\mathbf{A}_N$ is unit lower triangular, hence invertible, so $\R_N^{-1}=\mathbf{A}_N^{\mathsf T}(\R_p^{-1}\oplus\sigma^{-2}\I_{N-p})\mathbf{A}_N$. Multiplying out the blocks and scaling by $\sigma^2$ gives \eqref{eq:genstruct}. The Gram matrix $\Fb_N^{\mathsf T}\Fb_N$ has entries $\sum_m\alpha_{p+m-i}\alpha_{p+m-j}$ and bandwidth $p$, because each row of $\Fb_N$ occupies only $p{+}1$ consecutive columns. The sum runs over the full support of the taps, and equals $g_{|i-j|}$ of \eqref{eq:symbol}, unless both indices are below $p$ or both are at least $N{-}p$, that is, outside the two corner blocks. The boundary term $\T_p\oplus\mathbf{0}_{N-p}$ is confined to the first of them. Centrosymmetry is inherited from $\R_N$.
\end{proof}

Near the fold we use \emph{fold coordinates} $s=M{-}1{-}i$, which count positions outward from the block center: $s=0$ indexes the sample adjacent to the center.

\begin{theorem}[Fold of the generator]
\label{thm:genfold}
Let $N=2M$ with $M\ge p$, and let $\mathbf{E}=[\e_{M-1},\dots,\e_{M-p}]\in\mathbb{R}^{M\times p}$. For a $p{\times}p$ matrix $\mathbf{K}$ indexed in fold coordinates, $\mathbf{E}\mathbf{K}\mathbf{E}^{\mathsf T}$ is the $M{\times}M$ matrix that carries $\mathbf{K}$ in its trailing $p{\times}p$ block, rows and columns $M{-}p,\dots,M{-}1$, and is zero elsewhere. Then
\begin{equation}
\B_N\T_N\B_N^{\mathsf T}=\bigl(\T_M+\mathbf{E}\Sg^{(s)}\mathbf{E}^{\mathsf T}\bigr)\oplus\bigl(\T_M+\mathbf{E}\Sg^{(a)}\mathbf{E}^{\mathsf T}\bigr),
\label{eq:genfold}
\end{equation}
where
\begin{equation}
\begin{aligned}
\T_M+\mathbf{E}\Sg^{(s)}\mathbf{E}^{\mathsf T}&=\sigma^2\bigl(\R_M+\Hb_M\bigr)^{-1},\\
\T_M+\mathbf{E}\Sg^{(a)}\mathbf{E}^{\mathsf T}&=\sigma^2\bigl(\R_M-\Hb_M\bigr)^{-1}.
\end{aligned}
\label{eq:branchinv}
\end{equation}
The $p{\times}p$ matrices $\Sg^{(s)},\Sg^{(a)}$ are
\begin{equation}
\Sg^{(s)}=\Dl+\Gm,\qquad \Sg^{(a)}=\Dl-\Gm,
\label{eq:sigmas}
\end{equation}
\begin{equation}
[\Dl]_{s,t}=\sum_{m\ge1}\alpha_{m+s}\alpha_{m+t},\qquad
[\Gm]_{s,t}=g_{s+t+1},
\label{eq:DeltaGamma}
\end{equation}
so that $\Dl$ is the Gram matrix of the tail sequences $(\alpha_{s+1},\alpha_{s+2},\dots)$ of the filter taps and $\Gm$ is the Hankel matrix of the symbol coefficients \eqref{eq:symbol}. Both are polynomial in $a_1,\dots,a_p$ and independent of $M$.
\end{theorem}

In words: by the Markov property, the two halves of a block interact only through the $p$ samples on each side of the fold, and the generator, unlike the covariance, is nonzero only between samples at most $p$ apart. Folding therefore changes the half-size generator only in the $p{\times}p$ block at the fold. Two effects meet there: the whitening sums are truncated, producing $\Dl$, and the two halves couple across the fold, producing $\Gm$. Each branch is a half-size AR($p$) eigenproblem with $p$ modified boundary conditions.

\begin{proof}
\emph{Step 1 (fold).}
$\T_N$ is symmetric centrosymmetric, so $\B_N\T_N\B_N^{\mathsf T}$ has blocks $[\T_N]_{ij}\pm[\T_N]_{i,N-1-j}$. Since $\B_N$ is orthogonal, $\B_N\T_N\B_N^{\mathsf T}=\sigma^2\bigl(\B_N\R_N\B_N^{\mathsf T}\bigr)^{-1}$, so the blocks equal $\sigma^2(\R_M\pm\Hb_M)^{-1}$ by \eqref{eq:covfold}. It remains to compare them with $\T_M$.

\emph{Step 2 (restriction).}
Compare first $[\T_N]_{ij}$, $i,j\le M{-}1$, with $\T_M$ via Lemma~\ref{lem:gen}. The boundary terms coincide: restricted to $i,j\le M{-}1$, both are $\T_p\oplus\mathbf{0}_{M-p}$, supported on $i,j<p$ and independent of $N$. The Gram terms differ only by the truncation of the sum,
\[
[\Fb_N^{\mathsf T}\Fb_N-\Fb_M^{\mathsf T}\Fb_M]_{ij}
=\sum_{k=M}^{\min(i,j)+p}\alpha_{k-i}\alpha_{k-j},
\]
which is empty unless $\min(i,j)\ge M{-}p$, i.e., unless both indices lie in the trailing block. Substituting fold coordinates and $m=k{-}M{+}1$ turns the sum into $[\Dl]_{s,t}$ of \eqref{eq:DeltaGamma}.

\emph{Step 3 (wrap).}
The wrap entry $[\T_N]_{i,N-1-j}$ vanishes unless $|i-(N{-}1{-}j)|\le p$, i.e., unless $i{+}j\ge N{-}1{-}p$, which again forces $i,j\ge M{-}p$. Such an entry has row index $i\le M{-}1\le N{-}1{-}p$ and column index $N{-}1{-}j\ge M\ge p$, so it lies outside both corner blocks of Lemma~\ref{lem:gen} and takes the Toeplitz value $g_{N-1-i-j}=g_{s+t+1}=[\Gm]_{s,t}$. Adding the contributions of Steps 2--3 with the signs of Step 1 gives a correction confined to the trailing block, with the entries \eqref{eq:sigmas} in fold coordinates, which is \eqref{eq:genfold}.
\end{proof}

\begin{corollary}[Orders one and two]
\label{cor:small}
By direct evaluation of \eqref{eq:DeltaGamma}: for $p=1$, $\Dl=(\rho^2)$ and $\Gm=(-\rho)$, so $\Sg^{(s)}=-\rho(1{-}\rho)$ and $\Sg^{(a)}=\rho(1{+}\rho)$, recovering the two constants obtained for AR(1) in \cite{AR1}. For $p=2$, in fold coordinates,
\[
\Dl=\begin{pmatrix}a_1^2{+}a_2^2 & a_1a_2\\ a_1a_2 & a_2^2\end{pmatrix},\quad
\Gm=\begin{pmatrix}-a_1(1{-}a_2) & -a_2\\ -a_2 & 0\end{pmatrix}.
\]
\end{corollary}

\section{Factorization and complexity}
\label{sec:factor}

Let
\begin{equation}
\W_M\T_M\W_M^{\mathsf T}=\M_M=\operatorname{diag}(\mu_1,\dots,\mu_M),\quad \mu_1\le\dots\le\mu_M,
\label{eq:halfdiag}
\end{equation}
be the half-size diagonalization, and define the \emph{fold matrix}
\begin{equation}
\Pf=\W_M\mathbf{E}=\W_M[\e_{M-1},\dots,\e_{M-p}]\in\mathbb{R}^{M\times p},
\label{eq:foldmatrix}
\end{equation}
which collects the last $p$ coordinates of every half-size eigenvector, in fold order. Multiplying each branch of \eqref{eq:genfold} by $\W_M$ on the left and by $\W_M^{\mathsf T}$ on the right passes it to the half-size eigenbasis, where it becomes a diagonal matrix plus a rank-$p$ term:
\begin{equation}
\mathbf{G}_M^{(s)}=\M_M+\Pf\,\Sg^{(s)}\Pf^{\mathsf T},\qquad
\mathbf{G}_M^{(a)}=\M_M+\Pf\,\Sg^{(a)}\Pf^{\mathsf T}.
\label{eq:G}
\end{equation}
The eigenstructure of such updates is classical \cite{Golub73,BNS78}. If $\mathbf{G}_M\wb=\nu\wb$ (branch superscripts dropped) with $\nu$ distinct from all $\mu_m$ and $\qb=\Pf^{\mathsf T}\wb$, then $\wb=-(\M_M-\nu\I_M)^{-1}\Pf\Sg\qb$, and multiplying by $\Pf^{\mathsf T}$ gives a $p$-dimensional condition on $\qb$ alone, solvable only if
\begin{equation}
\det\bigl(\I_p+\Pf^{\mathsf T}(\M_M-\nu\I_M)^{-1}\Pf\,\Sg\bigr)=0.
\label{eq:secular}
\end{equation}
The eigenvalues of a branch are the roots of \eqref{eq:secular}, a rational function of $\nu$ with singularities at the $\mu_m$, and the corresponding unit eigenvectors are
\begin{equation}
\wb\propto(\M_M-\nu\I_M)^{-1}\Pf\,\Sg\,\qb(\nu),
\label{eq:evec}
\end{equation}
where $\qb(\nu)$ spans the null space of the $p{\times}p$ matrix in \eqref{eq:secular} at the root. The correction stages $\mathbf{Q}_M^{(s)},\mathbf{Q}_M^{(a)}$ collect the unit eigenvectors of $\mathbf{G}_M^{(s)},\mathbf{G}_M^{(a)}$ as rows, ordered by increasing eigenvalue, that is, by decreasing variance:
\begin{equation}
\begin{aligned}
\mathbf{Q}_M^{(s)}\,\mathbf{G}_M^{(s)}\,\mathbf{Q}_M^{(s)\mathsf T}&=\operatorname{diag}\bigl(\nu^{(s)}_1,\dots,\nu^{(s)}_M\bigr),\\
\mathbf{Q}_M^{(a)}\,\mathbf{G}_M^{(a)}\,\mathbf{Q}_M^{(a)\mathsf T}&=\operatorname{diag}\bigl(\nu^{(a)}_1,\dots,\nu^{(a)}_M\bigr),
\end{aligned}
\label{eq:stages}
\end{equation}
with each list in increasing order. Every quantity above depends only on $(a_1,\dots,a_p)$: all of it is computed once, offline, per source model.

\begin{theorem}[Self-similar factorization, even length]
\label{thm:factor}
For even $N=2M$ with $M\ge p$ and simple spectrum of $\R_N$, the factorization \eqref{eq:main} holds,
\[
\W_N=\PP_N\Bigl[\bigl(\mathbf{Q}_M^{(s)}\W_{M}\bigr)\oplus\bigl(\mathbf{Q}_M^{(a)}\W_{M}\bigr)\Bigr]\B_N,
\]
with $\PP_N$ the permutation that merges the two branches, each ordered by decreasing variance, into the decreasing order of \eqref{eq:klt}, as in Theorem~\ref{thm:universal}.
\end{theorem}

\begin{proof}
Write $\mathbf{F}_N=\bigl[(\mathbf{Q}_M^{(s)}\W_M)\oplus(\mathbf{Q}_M^{(a)}\W_M)\bigr]\B_N$ for the product of all factors of \eqref{eq:main} except $\PP_N$. By Theorem~\ref{thm:genfold} and \eqref{eq:G}, $\mathbf{F}_N\T_N\mathbf{F}_N^{\mathsf T}=\mathbf{Q}_M^{(s)}\mathbf{G}_M^{(s)}\mathbf{Q}_M^{(s)\mathsf T}\oplus\mathbf{Q}_M^{(a)}\mathbf{G}_M^{(a)}\mathbf{Q}_M^{(a)\mathsf T}$, which is diagonal by \eqref{eq:stages}. As a product of orthogonal factors, $\mathbf{F}_N$ is orthogonal, so its rows form a complete orthonormal eigensystem of $\T_N$, and hence of $\R_N$. Rows of the sum branch extend through $\B_N$ to symmetric eigenvectors of $\R_N$, rows of the difference branch to antisymmetric ones, each branch internally ordered by decreasing variance. Since the spectrum is simple, merging the two ordered branch lists into the global order is a well-defined permutation, constructed exactly as in the proof of Theorem~\ref{thm:universal}, and applying it as $\PP_N$ produces the KLT ordering. Row signs are free, as noted in Section~\ref{sec:prelim}.
\end{proof}

Comparing \eqref{eq:main} with \eqref{eq:universal}: up to row signs, the branch KLTs of Theorem~\ref{thm:universal} are $\mathbf{V}^{(s)}_M=\mathbf{Q}_M^{(s)}\W_M$ and $\mathbf{V}^{(a)}_M=\mathbf{Q}_M^{(a)}\W_M$, each the exact KLT of the same source at length $M$ followed by its correction stage. While the current length stays even and at least $2p$, the theorem applies again to $\W_M$, and the recursion terminates in dense \emph{base modules}: directly diagonalized transforms of odd length or of length below $2p$. Computing the stages through \eqref{eq:secular} and \eqref{eq:evec} assumes that no root coincides with a $\mu_m$ and that the fold matrix has no zero row. The exceptional cases are handled by standard deflation \cite{BNS78,GuEisenstat95}, and the factorization itself, which uses only that $\mathbf{Q}_M^{(s)},\mathbf{Q}_M^{(a)}$ are eigenvector matrices, is unaffected.

\textbf{Complexity.}
One fold replaces a dense $N$-point product by a butterfly and two dense $M$-point products, halving the count for any stationary source (Theorem~\ref{thm:universal}). Self-similarity multiplies the savings. By \eqref{eq:evec}, the row of a correction stage that belongs to the eigenvalue $\nu_i$ is a combination of $p$ copies of the corresponding row of the Cauchy matrix $[1/(\mu_m-\nu_i)]$, each scaled entrywise by a column of the fold matrix. Applying a stage therefore costs $p$ Cauchy matrix--vector products, each $O(M)$ at fixed accuracy by the fast multipole method \cite{Greengard87,Gerasoulis88}, as demonstrated at rank one in the DCT+ setting \cite{Fernandez25}. One recursion level then costs $O(pN)$, and with two half-size problems per level the total is $O(pN\log N)$ whenever the base modules have length below $2p$, that is, for $N=2^km$ with $m<2p$, and in particular for powers of two. The bound holds at fixed accuracy, with a constant that grows with the accuracy demanded. At clustered spectra the weights in \eqref{eq:evec} must be computed stably, as in \cite{GuEisenstat95}. Without a fast Cauchy method, recursion brings no further saving: dense correction stages cost as much as they save, and one stops after the single fold of Theorem~\ref{thm:universal}, keeping its factor of two.

\section{Example implementation}
\label{sec:impl}

The factorization is implemented in \textsc{arpklt} \cite{arpklt}, an open-source C toolbox. Design time evaluates $\Sg^{(s)}$ and $\Sg^{(a)}$ from \eqref{eq:sigmas} and \eqref{eq:DeltaGamma}, diagonalizes the two updates \eqref{eq:G} by a Jacobi sweep, and records the merged order. Run time executes \eqref{eq:main} literally. A test harness verifies the implementation against independently diagonalized full-matrix references over all even lengths $N=2,4,\dots,256$ and all orders $p\le\min(4,N{-}1)$: $1{,}779$ cases spanning real, conjugate-pair, near-unit-circle, and random stable pole configurations. All pass, with orthogonality residuals below $8{\times}10^{-15}$ and reference deviations below $2.5{\times}10^{-7}$, the latter limited by eigenvalue clustering at near-unit poles.

\section{Conclusions}
\label{sec:concl}

The fold of the KLT is universal. Its recursion is a property of the source: stationarity gives every source the split, which halves the cost, and all-pole structure gives self-similarity, closed-form rank-$p$ corrections, and an $O(pN\log N)$ recursion. The butterfly belongs to stationarity; the recursion, to the poles.


\begin{thebibliography}{27}

\bibitem{JayantNoll84}
N. S. Jayant and P. Noll,
{\it Digital Coding of Waveforms: Principles and Applications to Speech and Video},
Prentice-Hall, Englewood Cliffs, NJ, 1984.

\bibitem{ANR74}
N. Ahmed, T. Natarajan, and K. R. Rao,
``Discrete cosine transform,''
{\it IEEE Trans. Computers}, vol. C-23, no. 1, pp. 90--93, 1974.

\bibitem{RayDriver70}
W. D. Ray and R. M. Driver,
``Further decomposition of the Karhunen--Lo\`eve series representation of a stationary random process,''
{\it IEEE Trans. Inf. Theory}, vol. IT-16, no. 6, pp. 663--668, 1970.

\bibitem{Clarke81}
R. J. Clarke,
``Relation between the Karhunen--Lo\`eve and cosine transforms,''
{\it IEE Proc. F, Commun., Radar, Signal Process.}, vol. 128, no. 6, pp. 359--360, 1981.

\bibitem{Andrew73}
A. L. Andrew,
``Eigenvectors of certain matrices,''
{\it Linear Algebra Appl.}, vol. 7, no. 2, pp. 151--162, 1973.

\bibitem{CantoniButler}
A. Cantoni and P. Butler,
``Eigenvalues and eigenvectors of symmetric centrosymmetric matrices,''
{\it Linear Algebra Appl.}, vol. 13, no. 3, pp. 275--288, 1976.

\bibitem{Makhoul81}
J. Makhoul,
``On the eigenvectors of symmetric Toeplitz matrices,''
{\it IEEE Trans. Acoust., Speech, Signal Process.}, vol. 29, no. 4, pp. 868--872, 1981.

\bibitem{Morgera82}
S. D. Morgera,
``On the reducibility of finite Toeplitz matrices---applications in speech analysis and pattern recognition,''
{\it Signal Process.}, vol. 4, no. 5, pp. 425--443, 1982.

\bibitem{Trench88}
W. F. Trench,
``Numerical solution of the eigenvalue problem for symmetric rationally generated Toeplitz matrices,''
{\it SIAM J. Matrix Anal. Appl.}, vol. 9, no. 2, pp. 291--303, 1988.

\bibitem{Jain79}
A. K. Jain,
``A sinusoidal family of unitary transforms,''
{\it IEEE Trans. Pattern Anal. Mach. Intell.}, vol. PAMI-1, no. 4, pp. 356--365, 1979.

\bibitem{Egilmez20}
H. E. Egilmez, Y.-H. Chao, and A. Ortega,
``Graph-based transforms for video coding,''
{\it IEEE Trans. Image Process.}, vol. 29, pp. 9330--9344, 2020.

\bibitem{Gnutti25}
A. Gnutti, F. Guerrini, R. Leonardi, and A. Ortega,
``Variable-size symmetry-based graph Fourier transforms for image compression,''
{\it IEEE Trans. Circuits Syst. Video Technol.}, vol. 35, no. 12, pp. 12772--12787, 2025.

\bibitem{Fernandez25}
S. Fern\'andez-Mendui\~na, E. Pavez, and A. Ortega,
``Fast DCT+: A family of fast transforms based on rank-one updates of the path graph,''
in {\it Proc. IEEE Int. Conf. Acoust., Speech, Signal Process. (ICASSP)}, 2025, pp. 1--5.

\bibitem{IntDTT25}
S. Fern\'andez-Mendui\~na, E. Pavez, A. Ortega, T.-W. Huang, T. Nguyen Canh, G.-M. Su, and P. Yin,
``INT-DTT+: Low-complexity data-dependent transforms for video coding,''
arXiv:2511.17867, 2025.

\bibitem{AR1}
Y. A. Reznik,
``Direct factorization of the Karhunen--Lo\`eve transform of AR(1) sources,''
submitted to {\it IEEE Trans. Signal Process.}, 2026.
[Online]. Available: \url{https://arxiv.org/abs/2608.06522}

\bibitem{SPIE26}
Y. A. Reznik,
``Exact fast factorizations of the AR(1) Karhunen--Lo\`eve transform,''
in {\it Applications of Digital Image Processing XLIX, Proc. SPIE}, vol. 14217, 2026, paper 14217-43.

\bibitem{CSF77}
W.-H. Chen, C. H. Smith, and S. C. Fralick,
``A fast computational algorithm for the discrete cosine transform,''
{\it IEEE Trans. Commun.}, vol. COM-25, no. 9, pp. 1004--1009, 1977.

\bibitem{arpklt}
Y. A. Reznik,
``ARPKLT: symmetric-fold factorization of the AR($p$) Karhunen--Lo\`eve transform,''
open-source toolbox, 2026.
[Online]. Available: \url{https://github.com/yuriy-a-reznik/arpklt}

\bibitem{Makhoul75}
J. Makhoul,
``Linear prediction: A tutorial review,''
{\it Proc. IEEE}, vol. 63, pp. 561--580, 1975.

\bibitem{Iohvidov82}
I. S. Iohvidov,
{\it Hankel and Toeplitz Matrices and Forms: Algebraic Theory},
Birkh\"auser, Boston, MA, 1982.

\bibitem{Siddiqui58}
M. M. Siddiqui,
``On the inversion of the sample covariance matrix in a stationary autoregressive process,''
{\it Ann. Math. Statist.}, vol. 29, no. 2, pp. 585--588, 1958.

\bibitem{Galbraith74}
R. F. Galbraith and J. I. Galbraith,
``On the inverses of some patterned matrices arising in the theory of stationary time series,''
{\it J. Appl. Probability}, vol. 11, no. 1, pp. 63--71, 1974.

\bibitem{Golub73}
G. H. Golub,
``Some modified matrix eigenvalue problems,''
{\it SIAM Rev.}, vol. 15, no. 2, pp. 318--334, 1973.

\bibitem{BNS78}
J. R. Bunch, C. P. Nielsen, and D. C. Sorensen,
``Rank-one modification of the symmetric eigenproblem,''
{\it Numer. Math.}, vol. 31, pp. 31--48, 1978.

\bibitem{GuEisenstat95}
M. Gu and S. C. Eisenstat,
``A divide-and-conquer algorithm for the symmetric tridiagonal eigenproblem,''
{\it SIAM J. Matrix Anal. Appl.}, vol. 16, no. 1, pp. 172--191, 1995.

\bibitem{Greengard87}
L. Greengard and V. Rokhlin,
``A fast algorithm for particle simulations,''
{\it J. Comput. Phys.}, vol. 73, no. 2, pp. 325--348, 1987.

\bibitem{Gerasoulis88}
A. Gerasoulis,
``A fast algorithm for the multiplication of generalized Hilbert matrices with vectors,''
{\it Math. Comp.}, vol. 50, no. 181, pp. 179--188, 1988.

\end{thebibliography}
\end{document}